\documentclass[prb, twocolumn]{revtex4-2}
\usepackage{bm}
\usepackage{graphicx}
\usepackage{amsmath}
\usepackage{amssymb} 
\usepackage[T2A]{fontenc}
\usepackage[utf8]{inputenc} 
\usepackage{color}
\usepackage{xcolor}
\usepackage{upgreek}
\usepackage{subfigure}
\usepackage[unicode=true,colorlinks=true,citecolor=blue]{hyperref}
\usepackage{lipsum}
\usepackage{epsfig}
\usepackage{wrapfig}
\usepackage[normalem]{ulem}
\usepackage{units}
\usepackage{cancel}
\usepackage{float}
\usepackage{lipsum}
\usepackage{placeins}
\usepackage{ocgx}
\usepackage{mathtools}

\newcommand{\nix}[1]{}

\renewcommand{\Im}{\mathop{\rm Im}}
\renewcommand{\Re}{\mathop{\rm Re}}

\renewcommand{\phi}{\varphi}

\newcommand{\beq}{\begin{equation}}
	\newcommand{\eeq}{\end{equation}}
\newcommand\beqa{\begin{eqnarray}}
	\newcommand\eeqa{\end{eqnarray}}
\newcommand\ba{\begin{array}}
	\newcommand\ea{\end{array}}

\renewcommand{\Re}{\,\mathrm{Re}\,}
\NewCommandCopy{\inodot}{\i}
\renewcommand{\i}{\mathrm{i}}

\begin{document}

\title{Generation of dc currents by structured radiation in two-dimensional systems:\\The role of electron dispersion and scattering mechanisms}

\author{A. A. Gunyaga}
\email{gunyaga@coherent.ioffe.ru}
\affiliation{Ioffe Institute, 194021 St. Petersburg, Russia}
\author{M. V. Durnev}
\affiliation{Ioffe Institute, 194021 St. Petersburg, Russia}
\author{S. A. Tarasenko}
\affiliation{Ioffe Institute, 194021 St. Petersburg, Russia}

\begin{abstract}
    We present a theoretical study of the dc electric current generation by structured radiation. We develop a formalism suitable for describing these effects in two-dimensional systems with an arbitrary electron dispersion law and scattering mechanism. The contributions to the photocurrent arising from spatial variations in the intensity, polarization and phase of the electromagnetic field are calculated. We show that the sign and frequency dependences of the photocurrent contributions depend on the carrier spectrum and the dominant scattering mechanism. Explicit calculations are performed for graphene monolayer with linear dispersion and bilayer graphene with parabolic dispersion, for the cases of electron scattering by short-range and Coulomb centers.\\
    
\end{abstract}

\maketitle

\section{Introduction}

The interaction of structured light, including twisted light and vector beams \cite{Forbes2021, Knyazev2018}, with solid-state systems is currently a subject of intense research \cite{Quinteiro-Rosen:2022}. Of particular interest is the nonlocal response of semiconductors, topological insulators, and superconductors to spatially inhomogeneous electromagnetic fields, including the generation of electric and spin currents, spin textures \cite{Shintani2016, Waetzel2020, Mizushima:2023,Gunyaga:2023, Gunyaga:2026, Zuev:2025, Gunyaga:arXiv,Tamaya:arXiv}, and nonlinear optical effects \cite{Gunyaga:2025, Zuev:2026}. Photocurrents induced by twisted light and vector beams and sensitive to the orbital angular momentum of light have been experimentally observed in WTe$_2$ \cite{Ji2020}, GaAs \cite{Sederberg2020}, the Weyl semimetal TaIrTe$_4$ \cite{Lai2022}, as well as in graphene \cite{Session:2025} and GaAs quantum wells \cite{Oto:2026} in the quantum Hall regime. Unlike conventional photogalvanic effects in noncentrosymmetric crystals, where the direction of the photocurrent is determined by the local polarization of light \cite{Sturman_book, Ivchenko_book, Durnev2019}, these photocurrents originate from the spatial inhomogeneity of the electromagnetic field itself and are governed by its spatial structure.

In Ref.~\cite{Gunyaga:2023}, we developed a kinetic theory of electric current generation by structured light in two-dimensional conducting systems in the \textit{intra}band transport regime. The theory was formulated for charge carriers with a parabolic energy dispersion, with scattering treated within the relaxation-time approximation assuming energy-independent relaxation times identical for all angular harmonics of the distribution function.

In the present work, we extend this theory to a more general case, allowing for arbitrary carrier dispersion relations and relaxation times of the angular harmonics. We demonstrate that the frequency dependence and even the direction of the photocurrent are sensitive to the band structure and the dominant scattering mechanism. Furthermore, we identify additional contributions to the photocurrent that depend simultaneously on the phase structure and polarization of the electromagnetic field.

The paper is organized as follows. In Sec.~\ref{theory}, we present the kinetic theory of photocurrent generation by structured light. In Sec.~\ref{mechanisms}, we analyze the different contributions to the photocurrent and discuss their underlying microscopic mechanisms. In Sec.~\ref{roles}, we compare the frequency dependences of the photocurrents in systems with linear and parabolic energy dispersions, using monolayer and bilayer graphene as representative examples and considering electron scattering by short-range and Coulomb impurities.

\section{Kinetic theory}\label{theory}

Our aim is to calculate the dc (zero-frequency) electric current density $\bm j(\bm r)$ induced in a two-dimensional electron gas by a spatially inhomogeneous electromagnetic field oscillating at frequency $\omega$. The electric component of the field can generally be written as
\begin{equation}\label{Einc}
	\bm E(\bm r, t) = \bm E(\bm r)e^{-\i\omega t} + \mathrm{c.c.},
\end{equation}
where $\bm E(\bm r)$ is the complex amplitude of the electric field in the plane of the structure and $\bm r=(x,y)$ is the two-dimensional position vector. The magnetic component,
$$\bm B(\bm r,t) = \bm B(\bm r)e^{-\i\omega t} + \mathrm{c.c.},$$
is related to the electric one via Maxwell's equations.

In the two-dimensional model under consideration, the electrons are affected only by the in-plane components of the electric field, $E_x$ and $E_y$, and the out-of-plane component of the magnetic field, $B_z$. Maxwell's equations yield 
 \begin{equation}\label{Bzinc}
	B_z(\bm r) = -\i\frac{c}{\omega}\left[\frac{\partial E_y (\bm r)}{\partial x} - \frac{\partial E_x (\bm r)}{\partial y}\right],
\end{equation}
where $c$ is the vacuum speed of light.

To describe the kinetics of a degenerate electron gas in the quasiclassical regime ($\hbar\omega\ll E_F$, where $E_F$ is the Fermi energy), we introduce the electron distribution function $f(\bm p,\bm r,t)$. The distribution function obeys the Boltzmann equation
\begin{equation}\label{Boltzmann}
	\frac{\partial f}{\partial t} + \bm v\cdot\nabla f + e\left[\bm E(\bm r, t) + \frac{\bm v}{c}\times\bm B(\bm r, t)\right]\cdot\frac{\partial f}{\partial \bm p} = I\{f\}\,,
\end{equation}
where $\bm p = (p_x,\,p_y)$ and $\bm v = \partial\varepsilon/\partial \bm p = \bm p/m(\varepsilon)$ are the electron momentum and velocity, respectively, $\varepsilon(p)$ is the energy dispersion, $m(\varepsilon) = p/(d\varepsilon/dp)$ is the energy-dependent effective mass, $\nabla = (\partial_x,\,\partial_y)$ is the two-dimensional gradient operator, $e$ is the electron charge, and $I\{f\}$ is the collision integral.

We seek the solution of Eq.~\eqref{Boltzmann} by expanding the distribution function in powers of the electric field amplitude,
\begin{equation}\label{perturbation_series}
	f(\bm p,\bm r, t) = f_0 + \left[f_1(\bm p,\bm r)e^{-\i\omega t} + \mathrm{c.c.}\right] + f_2(\bm p,\bm r) + \ldots \,,
\end{equation}
where $f_0 = f_0(\varepsilon)$ is the equilibrium distribution function, $f_1(\bm p,\bm r)\propto E$ is the first-order correction describing the linear response, and $f_2(\bm p,\bm r)\propto EE^*,\,EB^*,\,BE^*$ is the time-independent second-order correction. The correction $f_2(\bm p,\bm r)$ determines the dc electric current density of interest,
\begin{equation}
	\bm j(\bm r) = e\nu\sum\limits_{\bm p}\bm vf_2(\bm p,\bm r)\,,
\end{equation}
where $\nu$ is the spin and/or valley degeneracy factor.

By substituting the expansion Eq.~\eqref{perturbation_series} into the Boltzmann equation Eq.~\eqref{Boltzmann}, we obtain a set of perturbative equations for the corrections $f_1$ and $f_2$:
\begin{align}
		&-\i\omega f_1 + \bm v\cdot \nabla f_1 + e\bm E(\bm r)\cdot\frac{\partial f_0}{\partial \bm p} = I\{f_1\},\label{f1_eq}\\
		\bm v\cdot\nabla f_2 &+ \left\{e\left[\bm E(\bm r) + \frac{\bm v}{c}\times\bm B(\bm r)\right]\frac{\partial f_1^*}{\partial\bm p} + \mathrm{c.c.}\right\} = I\{f_2\}.\label{f2_eq}
\end{align}
Equation~\eqref{f1_eq} determines the linear response. We first consider the local approximation, neglecting the gradient term, and recover the standard expression for the Drude conductivity, which comes into play in the subsequent calculations. By neglecting the gradient term in Eq.~\eqref{f1_eq}, multiplying the resulting equation by $\bm v$, and averaging over the directions of the electron momentum $\bm p$, we obtain
\begin{equation}
	- \i \omega \left<\bm v f_1\right> + e \left< \bm v \left(\bm E \cdot\frac{\partial f_0}{\partial \bm p}\right) \right> = - \frac{\left<\bm v f_1\right>}{\tau_1(\varepsilon)} \,,
\end{equation}
where
$$\tau_1(\varepsilon) = -\left<\bm v f\right>/\left<\bm v I\{f\}\right>$$
is the energy-dependent momentum relaxation time (the relaxation time of the first angular harmonic of the distribution function) governed by elastic electron scattering by static defects and quasielastic electron scattering by phonons. The angular brackets denote averaging over the momentum directions. Within the local approximation, the complex amplitude $\bm j_\omega(\bm r)$ of the electric current density oscillating at frequency $\omega$, $\bm j_{\omega}(\bm r,t)=\bm j_{\omega}(\bm r)e^{-\i\omega t}+\mathrm{c.c.}$, is given by the standard expression
\begin{equation}\label{j_w_local}
	\bm j_{\omega}^{\rm loc}(\bm r) = e\nu\sum\limits_{\bm p}\bm vf_1(\bm p,\bm r) = \sigma\bm E(\bm r)\,,
\end{equation}
where
\begin{equation}\label{sigma}
	\sigma = \frac{n e^2 \tau_1}{m(1-\i\omega\tau_1)}
\end{equation}
is the Drude conductivity, and
$$n = \nu m^2 v^2/(4\pi\hbar^2)$$
is the two-dimensional electron density. The effective mass $m$, velocity $v$, and relaxation time $\tau_1$ are evaluated at $\varepsilon = E_F$.

The second-order response to a spatially inhomogeneous field is obtained from Eq.~\eqref{f2_eq}. Multiplying this equation by $v_x$, averaging over the momentum directions, and making use of the relation
$$\left<v_x I\{f_2\}\right> = -\left<v_x f_2\right>/\tau_1(\varepsilon)\,$$
we obtain
\begin{multline}
	\left<v_x f_2\right> = -\tau_1 \bigl<v_x(\bm v\cdot \nabla f_2)\bigr>\\
	-e\tau_1\left<v_x\left(\bm E\cdot\frac{\partial f_1^*}{\partial \bm p}\right) + \mathrm{c.c.}\right>\\
	- \frac{e\tau_1}{c}\left<v_x\left[\bigl(\bm v\times\bm B\bigr)\cdot\frac{\partial f_1^*}{\partial \bm p}\right] + \mathrm{c.c.}\right> .
\end{multline}
Summing both sides of this equation over the electron momenta and integrating the second and third terms by parts, we arrive at the following expression for the $x$ component of the electric current density:
\begin{multline}\label{jx}
	j_x = - e\nu\sum\limits_{\bm p}\tau_1 v_x(\bm v\cdot\nabla f_2) + \frac{e^2 \nu \tau_1}{m}\left(E_x \sum_{\bm p} f_1^* + \mathrm{c.c.}\right) \\
	 + e^2\nu m\left(\frac{\tau_1}{m}\right)'\left[\sum\limits_{\bm p} v_x (\bm v \cdot \bm E) f_1^* + \mathrm{c.c.}\right] \\ + \frac{e^2 \nu \tau_1}{mc}
     \left(B_z \sum_{\bm p} v_y f_1^* + \mathrm{c.c.}\right) \,,
\end{multline}
where the prime symbol denotes the energy derivative evaluated at the Fermi energy. In deriving Eq.~\eqref{jx}, we have taken into account that $f_1 \propto df_0/d\varepsilon = -\delta(\varepsilon-E_F)$, thus all quantities entering the terms involving $f_1$ are evaluated at $\varepsilon=E_F$.

We assume that the characteristic length scale of spatial variations of the electric field $\bm E(\bm r)$ is much larger than the electron mean free path and retain only contributions to the current that are first order in spatial derivatives. The first term on the right-hand side of Eq.~\eqref{jx} already contains the gradient operator $\nabla$, and hence the correction $f_2$ can be calculated within the local approximation. The second term contains the correction to the electric charge density, $\rho_\omega = e\nu\sum_{\bm p} f_1$, which can be expressed using the continuity equation $-\i\omega\rho_\omega+\nabla\cdot\bm j_\omega=0$ and Eq.~\eqref{j_w_local} as $\rho_\omega=-\i(\sigma/\omega)\nabla\cdot\bm E$. The fourth term contains the magnetic field $B_z$, which is itself expressed in terms of spatial derivatives of the electric field components, see Eq.~\eqref{Bzinc}. Therefore, the correction $f_1$ entering this term can also be calculated within the local approximation, yielding $e\nu\sum_{\bm p}v_y f_1=\sigma E_y$. These considerations allow us to rewrite the expression for the current density as
\begin{widetext}
\begin{equation}
\begin{multlined}
	\label{jx_2}
	j_x = \frac{e\tau_1}{mc}\left(\sigma^*E_y^*B_z + \mathrm{c.c.}\right) 
    - \i \frac{e}{\omega}\left[\frac{\tau_1}{m} + \frac{mv^2}{2}\left(\frac{\tau_1}{m}\right)'\right]\bigl(\sigma E_x^* \, \nabla \cdot \bm E - \mathrm{c.c.}\bigr)\\
	+e^2\nu m\left(\frac{\tau_1}{m}\right)'\left[\left(E_x^*\sum\limits_{\bm p}\frac{v_x^2-v_y^2}{2}f_1 + E_y^*\sum\limits_{\bm p}v_xv_yf_1\right)+\mathrm{c.c.}\right]\\
	- e\nu\left(\frac{\partial}{\partial x}\sum\limits_{\bm p} \frac{\tau_1 v^2}{2}  f_2 \;+\; \frac{\partial}{\partial x}\sum\limits_{\bm p}\tau_1 \frac{v_x^2 - v_y^2}{2} f_2 \;+\; \frac{\partial}{\partial y}\sum\limits_{\bm p}\tau_1 v_xv_y f_2\right),
\end{multlined}
\end{equation}
\end{widetext}
\noindent where we have decomposed the product $v_\alpha v_\beta$ into angular harmonics,
\begin{equation}
	v_{\alpha}v_{\beta} = \frac{v^2}{2}\delta_{\alpha\beta} + \left(v_{\alpha}v_{\beta} - \frac{v^2}{2}\delta_{\alpha\beta}\right)
\end{equation}
with $\delta_{\alpha\beta}$ being the Kronecker delta.

We now evaluate the contributions to Eq.~\eqref{jx_2} involving $f_1$. Multiplying Eq.~\eqref{f1_eq} by $(v_x^2-v_y^2)/2$ and $v_xv_y$ and averaging over the momentum directions, we obtain
\begin{align}
	\!\!\!\!\left<\frac{v_x^2 - v_y^2}{2}f_1\right> &= -\frac{\tau_2}{1-\i\omega\tau_2}\left<\frac{v_x^2 - v_y^2}{2}\bigl(\bm v\cdot\nabla f_1\bigr)\right>, \label{2nd_harmonic_f1_1}\\
	\bigl<v_xv_yf_1\bigr> &= -\frac{\tau_2}{1-\i\omega\tau_2}\bigl<v_xv_y(\bm v\cdot\nabla f_1)\bigr>\,,\label{2nd_harmonic_f1_2}
\end{align}
where
$$\tau_2(\varepsilon) = -\left<v_xv_y f\right>/\left<v_xv_y I\{f\}\right>$$
is the relaxation time of the second angular harmonic of the distribution function. Since the right-hand sides of Eqs.~\eqref{2nd_harmonic_f1_1} and~\eqref{2nd_harmonic_f1_2} already contain spatial gradients, it is sufficient to evaluate the correction $f_1$ entering these expressions within the local approximation. In this approximation, $f_1$ contains only the first angular harmonic, and the following relation holds:
\begin{equation}
	\bigl<v_{\alpha}v_{\beta}v_{\gamma}f_1\bigr> = \frac{v^2}{4}\bigl<(v_{\alpha}\delta_{\beta\gamma} + v_{\beta}\delta_{\alpha\gamma} + v_{\gamma}\delta_{\alpha\beta})f_1\bigr> \,.
\end{equation}
Using this relation and summing Eqs.~\eqref{2nd_harmonic_f1_1} and~\eqref{2nd_harmonic_f1_2} over the electron momenta, we obtain
\begin{align}
	\!\!e\nu\sum\limits_{\bm p}\frac{v_x^2 - v_y^2}{2}f_1 &= -\frac{\tau_2v^2\sigma}{4(1-\i\omega\tau_2)}\left(\frac{\partial E_x}{\partial x} - \frac{\partial E_y}{\partial y}\right), \label{2nd_harmonic_sum_f1_1} \\
	e\nu\sum\limits_{\bm p}v_xv_yf_1 &= -\frac{\tau_2v^2\sigma}{4(1-\i\omega\tau_2)}\left(\frac{\partial E_y}{\partial x} + \frac{\partial E_x}{\partial y}\right). \label{2nd_harmonic_sum_f1_2}
\end{align}

\begingroup
\renewcommand{\arraystretch}{2.3}
\begin{table*}[hpbt]
	\begin{center}
		\begin{tabular}{l | c | c}
			\hline\hline
			$Q_1$ & $\displaystyle \qquad  \left\{\frac{\xi E_F}{2}
			\mu' \frac{\tau_1 - \tau_2 + 2 \omega^2 \tau_1 \tau_2^2}{1 + \omega^2\tau_2^2} - 2\tau_{\varepsilon}\left[\left(1 - \xi E_F  \frac{m'}{m} \right) \mu +\xi E_F \mu' 
			\right] \right\} \frac{e}{|e|} \Re\sigma \qquad$ & $\propto \nabla S_0$ \\
			$Q_2$ & $\displaystyle \left[\left( \mu +   \frac{\xi E_F}{2} \mu' \right)(\tau_1-2\tau_2) -  \mu \,\xi E_F\, m \left( \frac{\tau_2}{m} \right)'\right] \frac{e}{|e|} \Re\sigma$ & $\propto \nabla S_{1,2}$\\
			$Q_3$ & $\displaystyle \frac{1}{\omega} \left(\mu + \frac{\xi E_F}{2} \mu' \frac{1 - \omega^2\tau_1\tau_2}{1+\omega^2\tau_2^2}\right) \frac{e}{|e|} \Re\sigma $ & $\propto \nabla S_{3}$\\
			$Q_4$ & $\displaystyle \frac{1}{\omega} \left\{2 \mu + \xi E_F \mu' \left[1 + \frac{\omega^2\tau_2(\tau_1+\tau_2)}{1 + \omega^2\tau_2^2}\right]\right\} 
			\frac{e}{|e|} \Re\sigma$ & $\propto S_0 \nabla\varphi$\\
			$Q_5$ & $\displaystyle \frac{\xi E_F \mu'  }{\omega} \frac{e}{|e|} \Re\sigma$ & $\propto S_{1,2}\nabla\varphi$\\
			$Q_6$ & $\displaystyle \xi E_F \mu' \frac{\tau_1 + \tau_2}{1 + \omega^2\tau_2^2} \frac{e}{|e|} \Re\sigma$ & $\propto S_3\nabla\varphi$\\[0.8ex]
			\hline\hline
		\end{tabular}
		\caption{Analytical expressions for the coefficients $Q_j$ determining the individual contributions to the photocurrent Eq.~\eqref{result} induced by structured light. The parameter $\xi = m(E_F)v_F^2/(2E_F)$ characterizes the nonparabolicity of the energy dispersion, with $\xi = \alpha/2$ for a power-law dispersion $\varepsilon(p)\propto p^\alpha$. The relaxation times $\tau_1$ and $\tau_2$, the mobility $\mu$, the effective mass $m$, and their energy derivatives are evaluated at $\varepsilon=E_F$.}
		\label{tab1}
	\end{center}
\end{table*}
\endgroup

We next evaluate the contributions to Eq.~\eqref{jx_2} involving the correction $f_2$ using Eq.~\eqref{f2_eq} within the local approximation, i.e., neglecting the terms involving the gradient term and the magnetic field. The first contribution contains a sum of the form $\sum_{\bm p}F(\varepsilon)f_2$, where $F(\varepsilon)$ is some function of energy. Expanding $F(\varepsilon)$ in a Taylor series near the Fermi energy $E_F$, we obtain
\begin{equation}
\sum_{\bm p}F(\varepsilon) f_2 = F'(E_F) \sum_{\bm p} (\varepsilon - E_F) f_2\:,
\end{equation}
since, for a degenerate electron gas, $f_2$ contains only terms proportional to $\delta(\varepsilon-E_F)$ and $\delta'(\varepsilon-E_F)$, and
$$\sum_{\bm p}f_2=0$$
within the local approximation. The quantity
$$K=\nu\sum_{\bm p}(\varepsilon-E_F)f_2$$
is the excess kinetic energy density of the electron gas. It can be determined by balancing the absorbed power $2\,\mathrm{Re}\,\sigma|\bm E|^2$ against the energy loss rate $K/\tau_\varepsilon$, where $\tau_\varepsilon$ is the electron energy relaxation time. This yields
\begin{multline}\label{zero_harmonic_f2}
	\sum\limits_{\bm p}\frac{\tau_1 v^2}{2}f_2 = \frac{2  \tau_{\varepsilon} }{\nu}\left[ \left( \frac{m v^2}{2} \right)' \frac{\tau_1}{m} + \frac{m v^2}{2}\left(\frac{\tau_1}{m}\right)'\right]  \\ \times |\bm E|^2 \Re\sigma .
\end{multline}

The remaining sums in Eq.~\eqref{jx_2} involving the correction $f_2$ can also be evaluated using Eq.~\eqref{f2_eq} within the local approximation. The corresponding calculation yields
\begin{align}
	& \sum\limits_{\bm p}\tau_1 \frac{v_x^2 - v_y^2}{2}f_2 \label{2nd_harmonic_sum_f2_1} \\
    & = \frac{2}{\nu} \left[\frac{\tau_1\tau_2}{m} + \frac{m^2v^2}{4}\left(\frac{\tau_1\tau_2}{m^2}\right)'\right] (|E_x|^2 - |E_y|^2) \Re\sigma, \nonumber \\
	& \sum\limits_{\bm p} \tau_1 v_xv_yf_2 \label{2nd_harmonic_sum_f2_2} \\
    &= \frac{2}{\nu} \left[\frac{\tau_1\tau_2}{m} + \frac{m^2v^2}{4}\left(\frac{\tau_1\tau_2}{m^2}\right)'\right] (E_xE_y^* + E_x^*E_y) \Re\sigma \nonumber .
\end{align}

Finally, collecting all the contributions to $j_x$ given by Eq.~\eqref{jx_2} and performing similar calculations for the component $j_y$, we arrive at a general expression for the electric current density $\bm j$ induced by structured light. It is convenient to represent the current density as a sum of three contributions,
\begin{equation}\label{result}
	\bm j = \bm j^{\mathrm{th}} + \bm j^{\mathrm{pol}} + \bm j^{\mathrm{ph}},
\end{equation}
where
\begin{eqnarray}
	&\bm j^{\mathrm{th}} = Q_1 \nabla S_0,\label{jth}\\[1.5ex]
	&\bm j^{\mathrm{pol}} = Q_2\bigl(\tilde\nabla S_1 + \bm n\times\tilde\nabla S_2\bigr) - Q_3\bm n\times\nabla S_3\,,\label{jpol}\\[1.5ex]
	&\begin{multlined}
	\bm j^{\mathrm{ph}} = Q_4\,\Im\bigl(E_x^*\nabla E_x + E_y^*\nabla E_y\bigr)\\[0.5ex]
	+ Q_5\,\Im\bigl[\bm E^* (\nabla \cdot \bm E) - \bm E^* \times (\nabla \times \bm E)\bigr] \\[0.5ex]
	+ Q_6\,\Re\bigl[\bm E^* (\nabla \cdot \bm E) - (\bm E^*\cdot\nabla)\bm E\bigr] .
	\end{multlined}
    \label{jph}
\end{eqnarray}
The six linearly independent coefficients $Q_j$ are listed in the Tab.~\ref{tab1}, $\nabla=(\partial_x,\partial_y,0)$ and $\tilde\nabla=(\partial_x,-\partial_y,0)$ are the differential operators involving the in-plane coordinates, $\bm n=(0,0,1)$ is the unit vector normal to the layer, and
\begin{gather}
	S_0=|E_x|^2+|E_y|^2,\quad S_1=|E_x|^2-|E_y|^2, \nonumber\\[1ex]
	S_2=E_xE_y^*+E_x^*E_y,\quad S_3=\i(E_xE_y^*-E_x^*E_y).\nonumber
\end{gather}
For radiation incident nearly normally on the layer, the quantities $S_j$ correspond to the unnormalized Stokes parameters: $S_0$ characterizes the radiation intensity, while the dimensionless ratios $S_1/S_0$, $S_2/S_0$, and $S_3/S_0$ characterize degrees of linear polarization in the $xy$ coordinate frame, linear polarization in the diagonal $x'y'$ coordinate frame, and circular polarization, respectively. The coefficients $Q_j$ in the Tab.~\ref{tab1} are expressed in terms of the electron mobility $\mu=|e|\tau_1/m$ and its energy derivative evaluated at the Fermi energy. We also introduce a dimensionless parameter $\xi$ characterizing the nonparabolicity of the energy dispersion, defined as the ratio of $mv^2/2$ evaluated at $\varepsilon=E_F$ to the Fermi energy $E_F$. For a power-law dispersion $\varepsilon(p)\propto p^\alpha$ with integer $\alpha$, this parameter is given by $\xi=\alpha/2$.

The expression for the electric current density Eq.~\eqref{result} with the individual contributions given by Eqs.~\eqref{jth}--\eqref{jph} and the coefficients $Q_j$ listed in the Tab.~\ref{tab1}, constitutes the main result of this work. It describes the photocurrent density induced by structured light in two-dimensional electron systems with an arbitrary energy dispersion $\varepsilon(p)$ and arbitrary relaxation times.

In the following section, we discuss the microscopic mechanisms underlying the individual contributions to the photocurrent and present calculations of the current density for material parameters and scattering mechanisms relevant to real systems.

\section{Discussion}\label{discussion}
\subsection{Underlying physical mechanisms}\label{mechanisms}

The photocurrent described by Eqs.~\eqref{result}--\eqref{jph} includes six linearly independent contributions that differ in their symmetry and microscopic origin. These contributions are classified into three groups. The current $\bm j^{\mathrm{th}}$ is proportional to the intensity gradient of the incident radiation, the current $\bm j^{\mathrm{pol}}$ arises from spatial variations of the radiation polarization, and the current $\bm j^{\mathrm{ph}}$ originates from spatial variations of the phase of the electromagnetic field.

(I) The dominant contribution to $\bm j^{\mathrm{th}}$, see the coefficient $Q_1$ in Tab.~\ref{tab1}, originates from spatially inhomogeneous heating of the electron gas and is a manifestation of the photothermoelectric effect. This contribution is proportional to the energy relaxation time $\tau_\varepsilon$, which at low temperatures is much longer than the relaxation times $\tau_1$ and $\tau_2$ of the angular harmonics governed by elastic scattering. In addition to the photothermoelectric contribution, the coefficient $Q_1$ contains a small contribution unrelated to electron heating. This contribution is nonzero if the electron mobility $\mu$ depends on energy. Microscopically, it originates from variations in the local conductivity caused by oscillations of the electron density and from the emergence of the second angular harmonic in the distribution function $f_1$ due to the gradient term $\bm v\cdot\nabla f_1$.

(II) The photocurrent $\bm j^{\mathrm{pol}}$ arises from spatial variations of the radiation polarization and can be generated even if the radiation intensity is spatially uniform. It contains two contributions, proportional to $Q_2$ and $Q_3$, which originate from spatial variations of linear and circular polarization, respectively.

The terms in $Q_2$ involving $\tau_2$ arise from the optical alignment of electron momenta by the high-frequency field~\cite{Zakharchenya:1982, Merkulov:1991, Durnev2021b, Saroka:2022}, see Eqs.~\eqref{2nd_harmonic_sum_f2_1} and~\eqref{2nd_harmonic_sum_f2_2}. If the linear polarization varies in space, the resulting spatially inhomogeneous optical alignment gives rise to a direct electric current~\cite{Gunyaga:2026}. In addition to the optical alignment mechanism, the photocurrent proportional to $Q_2$ contains a contribution arising from oscillations of the local electron density at the field frequency.

The photocurrent proportional to $Q_3$, arising from spatial variations of circular polarization, contains a contribution associated with oscillations of the local electron density at the field frequency, as well as a contribution involving $\tau_2$. The presence of the latter contribution may seem surprising at first sight, since the optical alignment of electron momenta is usually associated with linear rather than circular polarization of radiation. In fact, the term involving $\tau_2$ in the coefficient $Q_3$ originates from the second angular harmonic of the distribution function $f_1$, oscillating at frequency $\omega$, rather than from that of the stationary correction $f_2$. The second angular harmonic in $f_1$ emerges due to the spatial inhomogeneity of the field through the gradient term $\bm v\cdot\nabla f_1$. Its emergence does not require linear polarization and occurs even for unpolarized radiation, see the discussion of the current $\bm j^{\mathrm{th}}$ in the paragraph (I).

(III) The group of contributions constituting photocurrent $\bm j^{\mathrm{ph}}$ arises from spatial variations of the phase of electromagnetic field in the electron gas plane and can be attributed to photon drag effects. To illustrate this, we consider an electric field of the form $\bm E(\bm r)=\bm E_0e^{\i\varphi(\bm r)}$ with spatially uniform intensity and polarization but a spatially varying phase $\varphi(\bm r)$ in the $xy$ plane. In this case, the current $\bm j^{\mathrm{ph}}$ takes the form
\begin{multline}\label{drag}
\bm j^{\mathrm{ph}} = Q_4\,S_0\nabla\varphi \\
+ Q_5\bigl(S_1\tilde\nabla\varphi + S_2\,\bm n\times\tilde\nabla \varphi\bigr) 
+ Q_6\,S_3\,\bm n\times \nabla\varphi.
\end{multline}
Equation~\eqref{drag} demonstrates that $\bm j^{\mathrm{ph}}$ represents a generalization of the photon drag effect to fields with an arbitrary spatial phase profile. The contribution proportional to $Q_4$ describes polarization-independent photon drag, whereas the contributions proportional to $Q_5$ and $Q_6$ describe photon drag effects sensitive to the linear and circular polarization of radiation, respectively. In the particular case of $\varphi(\bm r)=\bm q\cdot\bm r$, where $\bm q$ is the in-plane component of the radiation wave vector, and a linear energy dispersion, the expressions for the coefficients $Q_4$, $Q_5$, and $Q_6$ listed in Tab.~\ref{tab1} agree with the results of previous calculations of the photon drag effect in graphene~\cite{Karch2010,Glazov2014}.

\subsection{The role of electron energy dispersion\\and scattering potential}\label{roles}

The frequency dependences and signs of the coefficients $Q_j$ describing photocurrent contributions of different symmetries are governed by the carrier energy dispersion and the dominant scattering mechanism. The dispersion relation $\varepsilon(p)$ determines the energy dependence of the effective mass $m(\varepsilon)$, while the scattering mechanism, together with the energy dispersion, determines the relation between the relaxation times $\tau_1$ and $\tau_2$ and their energy dependences. As follows from the Tab.~\ref{tab1}, the coefficients $Q_j$ are proportional to either the electron mobility $\mu=|e|\tau_1/m$ at the Fermi energy or its energy derivative $\mu'$, which therefore also depends on the energy dispersion and scattering mechanism.

\begin{figure*}
	\centering
	\includegraphics[width=0.85\linewidth]{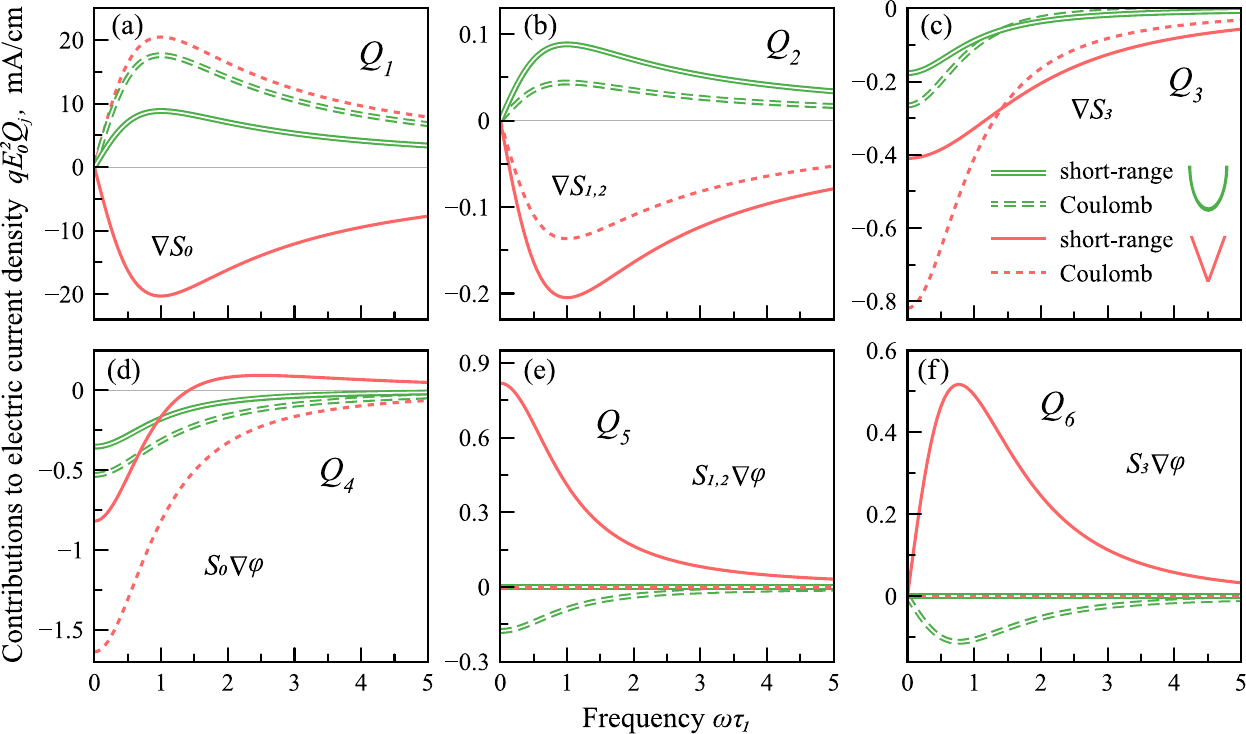}
	\caption{Frequency dependences of the contributions to the photocurrent $\bm j$ corresponding to the coefficients $Q_j$ listed in Tab.~\ref{tab1} for parabolic and linear energy dispersions and electron scattering by short-range and Coulomb impurities. Double green lines show the results calculated for the parameters of bilayer graphene (parabolic dispersion), while single red lines show those calculated for the parameters of monolayer graphene (linear dispersion). Solid and dashed lines correspond to scattering by short-range impurities and charged impurities with a Coulomb potential, respectively. Panels (a)--(c) show the current contributions arising from spatial gradients of the radiation intensity, linear polarization, and circular polarization. Panels (d)--(f) show the contributions arising from spatial variations of the phase of electromagnetic field. The calculations are performed for $n=5\cdot10^{11}\text{ cm}^{-2}$, $\tau_1(E_F)=1\text{ ps}$, $\tau_\varepsilon=50$~ps, $q=0.1(\omega/c)$, and $E_0\approx0.44\text{ kV/cm}$ (corresponding to a radiation intensity of $I=1\text{ kW/cm}^2$). The remaining parameters are specified in the main text.
	}
	\label{fig1}
\end{figure*}

Fig.~\ref{fig1} shows the frequency dependences of the photocurrent contributions determined by the coefficients $Q_j$ for (i) parabolic and (ii) linear energy dispersions and electron scattering by short-range and Coulomb impurities. The quantities plotted on the vertical axes are the photocurrent densities $qE_0^2Q_j$, where $E_0$ is the magnitude of the complex electric field amplitude and $q$ is the characteristic wave vector associated with the length scale of spatial variations of the field in the sample plane.

(i) The double green curves in Fig.~\ref{fig1} are calculated for the parameters of bilayer graphene, which is characterized by a parabolic energy dispersion $\varepsilon(p)=p^2/2m$ with an energy-independent effective mass $m=0.03m_0$, where $m_0$ is the free electron mass. The chosen carrier density $n=5\cdot10^{11}\text{ cm}^{-2}$ corresponds to a Fermi energy of $E_F\approx20\text{ meV}$. For scattering by short-range impurities, the relaxation times $\tau_1$ and $\tau_2$ are equal and energy independent. Consequently, the energy derivative of the mobility vanishes, and so do many of the terms in the coefficients $Q_j$. In particular, $Q_5=Q_6=0$, so that the photon drag effect is insensitive to the polarization of the incident radiation. For scattering by charged impurities with a Coulomb potential $\tau_1=2\tau_2\propto\varepsilon$, and the mobility $\mu$ becomes energy dependent, with $\xi E_F\mu'=\mu$. In this case, polarization-sensitive contributions to the photon drag current emerge and become comparable in magnitude to the polarization-independent contribution.

\begin{figure*}
	\centering
	\includegraphics[width=0.9\linewidth]{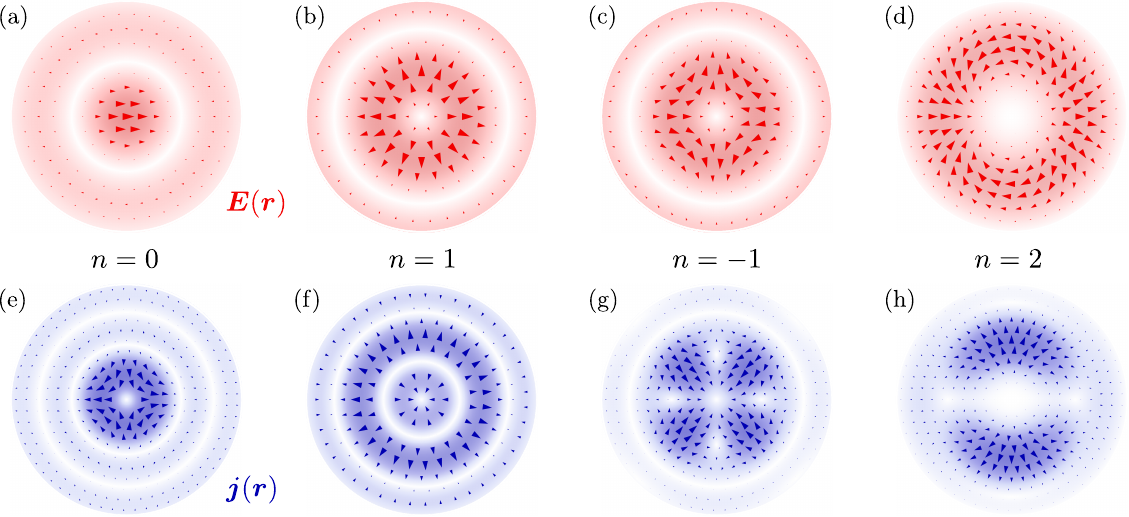}
	\caption{
			Spatial distributions of the electric field amplitude $\bm E(\bm r)$ and the induced photocurrent density $\bm j(\bm r)$ for vector Bessel beams. In panels (a)--(d), red arrows indicate the direction and magnitude of $\bm E(\bm r)$ for vector beams with winding numbers $n=0$, $1$, $-1$, and $2$, respectively. The radiation intensity is additionally encoded by the background color saturation. In panels (e)--(h), blue arrows show spatial distributions of the photocurrents $\bm j(\bm r)$ induced by the corresponding beams, with the magnitude of the current density additionally encoded by the background color intensity. The distributions are calculated for the parameters of monolayer graphene with short-range scatterers at $\omega\tau_1=1$, excluding the photocurrent contribution proportional to $Q_1$ arising from the radiation intensity gradient.
	}
	\label{fig2}
\end{figure*}

(ii) The red curves in Fig.~\ref{fig1} are calculated for the parameters of monolayer graphene with a linear energy dispersion $\varepsilon=v_0p$, where $v_0$ is the constant carrier velocity. The electron density $n=5\cdot10^{11}\text{ cm}^{-2}$ and the velocity $v_0=c/300$ correspond to a Fermi energy of $E_F\approx80\text{ meV}$ and an effective mass of $m(E_F)=E_F/v_0^2\approx0.013m_0$. In systems with a linear energy dispersion, the effective mass $m(\varepsilon)=\varepsilon/v_0^2$ increases linearly with energy. For scattering by Coulomb impurities, $\tau_1=3\tau_2\propto\varepsilon$, and hence the mobility $\mu=|e|\tau_1/m$ is energy independent. In this case, the photon drag coefficients $Q_5$ and $Q_6$ vanish, as for bilayer graphene with short-range impurities. The coefficient $Q_2$, describing the photocurrent induced by spatial variations of linear polarization, has opposite signs for systems with parabolic and linear energy dispersions.

Scattering of electrons with a linear energy dispersion by short-range impurities, for which $\tau_1=2\tau_2\propto\varepsilon^{-1}$, gives rise to two interesting features. First, as seen in Fig.~\ref{fig1}(a), the coefficient $Q_1$ describing the photothermoelectric current is negative, meaning that electrons flow toward regions of higher radiation intensity. This behavior is associated with the negative energy derivative of the mobility, $\mu'<0$ ($\xi E_F\mu'=-\mu$), i.e., hotter electrons have lower mobility. A related phenomenon of anomalous thermal diffusion in graphene, when the particle flux is directed toward regions of higher local temperature, was theoretically investigated in Ref.~\cite{Pan:2020}. Second, the coefficient $Q_4$, describing polarization-independent photon drag, reverses its sign at the field frequency $\omega_0=1/\sqrt{\tau_1\tau_2}$. The photocurrents arising from the phase structure of the field are therefore expected to exhibit the maximum sensitivity to the radiation polarization in the vicinity of $\omega_0$.

Fig.~\ref{fig2} shows examples of the spatial distributions of the electric field amplitude $\bm E(\bm r)$ and the radiation-induced photocurrent density $\bm j(\bm r)$, calculated for the parameters of monolayer graphene. We consider vector Bessel beams within the paraxial approximation, for which the spatial distribution of the electric field is given by
\begin{equation}\label{vector_beam}
	\bm E(\bm r) = E_0 J_n(qr) \bm e_n(\theta)\,,
\end{equation}
where $E_0$ is the field amplitude, $J_n$ is the Bessel function of order $n$, $q$ is the in-plane component of the wave vector, $r$ and $\theta$ are the polar coordinates, and $\bm e_n(\theta)=(\cos n\theta,\ \sin n\theta)$ is the polarization vector. The winding number $n$ is an integer specifying the number of complete rotations of the polarization vector $\bm e_n(\theta)$ upon encircling the beam axis.

For beams of the form Eq.~\eqref{vector_beam}, the photocurrent consists of three contributions proportional to the coefficients $Q_1$, $Q_2$, and $Q_6$. The contribution proportional to $Q_1$, governed by the radiation intensity gradient, is insensitive to the polarization and phase of the field, and is therefore omitted in Fig.~\ref{fig2}. The contribution proportional to $Q_2$ is governed by the spatial gradients of the Stokes parameters $S_1$ and $S_2$ associated with linear polarization and exhibits a complex spatial pattern reflecting the polarization texture of the beam. The contribution proportional to $Q_6$ is sensitive to both the spatial phase profile and the circular polarization of the radiation, see Eq.~\eqref{drag}. The emergence of the photocurrent proportional to $Q_6$ under excitation by vector beams of the form Eq.~\eqref{vector_beam} can be understood by noting that such beams can be viewed as superpositions of twisted Bessel beams carrying opposite projections of the orbital angular momentum and having orthogonal circular polarizations~\cite{Maurer:2007}. The individual photocurrent contributions, proportional to $Q_6$, generated by these twisted beams thus add up, giving rise to a radially directed photocurrent.
	
\section{Conclusions}

The kinetic theory of electric current generation by structured light has been extended to two-dimensional electron systems with arbitrary isotropic energy dispersions and arbitrary relaxation times. All six linearly independent contributions to the photocurrent have been calculated: three contributions arising from spatial variations of the radiation intensity, linear polarization, and circular polarization, and three contributions sensitive to the phase structure of the electromagnetic field. The results for two-dimensional systems with parabolic and linear energy dispersions have been compared for two types of scattering potentials: short-range and Coulomb potentials. It has been shown that the signs and frequency dependences of the individual photocurrent contributions are governed by carrier energy dispersion and dominant scattering mechanism.\\

{\bf Funding:} 
A.A.G. and M.V.D. acknowledge support from the Basis Foundation for the Advancement of Theoretical Physics and Mathematics.\vspace{5em}

\bibliographystyle{apsrev4-1-customized}
\bibliography{bibliography}\vspace{0.1em}

\end{document}